\newcommand{\be}{\begin{equation}}
\newcommand{\ee}{\end{equation}}
\newcommand{\bea}{\begin{eqnarray}}
\newcommand{\eea}{\end{eqnarray}}

\documentclass[prd,aps,floats,nofootinbib,tightenlines]{revtex4-2}
\usepackage{epsfig,graphicx}
\usepackage{color}
\usepackage{amsmath}
\usepackage{amsfonts}
\usepackage{amssymb}
\usepackage{textcomp}
\usepackage{multirow}
\usepackage{booktabs}

\begin{document}

\title{Higher-order cross-correlations of conserved charges in the SU(3)
Polyakov loop extended Nambu--Jona-Lasinio model along the QCD freeze-out curve}

\author{A.~Sarkar}
\email{amal.sarkar@cern.ch}
\author{P.~Deb}
\email{paramita.dab83@gmail.com}
\author{R.~Varma}
\email{raghava.varma@cern.ch}
\affiliation{$^{*}$School of Physical Sciences, Indian Institute of Technology Mandi,
Kamand, Mandi--175005, India}
\affiliation{$^{\dag\ddag}$Department of Physics, Indian Institute of Technology Bombay,
Powai, Mumbai--400076, India}

\def\be{\begin{equation}}
\def\ee{\end{equation}}
\def\bearr{\begin{eqnarray}}
\def\eearr{\end{eqnarray}}

\begin{abstract}
We present a study of higher-order cross-correlations among the conserved charges baryon number ($B$), electric charge ($Q$), and strangeness ($S$) in the three-flavor SU(3) Polyakov loop extended Nambu--Jona-Lasinio (PNJL) model across six configurations (two interaction orders $\times$ three system volumes). The three six-quark (6q) configurations yield reliable susceptibility ratios across the full Beam Energy Scan (BES) range; the eight-quark (8q) set fails key consistency checks at finite $\mu_B$ and is not used for susceptibility predictions. The leading-order ratios $C_{BS}=-\chi_{BS}/\chi_{BB}$, $C_{BQ}=\chi_{BQ}/\chi_{BB}$, and $C_{QS}=-\chi_{QS}/\chi_{QQ}$, together with their fourth-order counterparts, are evaluated at the \emph{physical} chemical freeze-out conditions $(T_{\rm f.o.},\mu_B)$ from $\sqrt{s_{NN}}=2.4$~GeV (HADES/GSI) to $200$~GeV (top RHIC energy), with strangeness neutrality ($n_S=0$) and isospin constraint ($n_Q/n_B=0.4$) imposed self-consistently at each point. The baryon-strangeness ratio $C_{BS}$ rises monotonically from near zero at the lowest energies to $\approx0.47$--$0.50$ at $\sqrt{s_{NN}}=200$~GeV for the six-quark cases. All six-quark configurations remain in a quasi-confined phase ($\Phi\leq0.08$) throughout the BES range, and the volume spread is $\Delta C_{BS}\approx0.025$ at $\sqrt{s_{NN}}=7.7$~GeV. The baryon-charge ratio $C_{BQ}$ lies within $3\%$ of the model-independent limit $n_Q/n_B=0.4$ at low energies and decreases toward $\approx0.25$--$0.26$ at top RHIC energy. The charge-strangeness ratio $C_{QS}$ is negative throughout and deepens monotonically to $\approx-0.21$ at $200$~GeV, remaining less negative than both the HRG and lattice QCD band. All results are compared with Hadron Resonance Gas predictions and available lattice QCD data, and the QCD phase diagram, including critical endpoint locations, is presented. These calculations provide quasiparticle (fixed mean-field) PNJL predictions for the off-diagonal cumulant matrix, to be measured at RHIC BES-II, FAIR (CBM), and NICA (MPD); the gap between PNJL and lattice QCD in $C_{QS}$, and the approach of $C_{BS}$ to the lattice band at top RHIC energy, together identify the onset of strangeness activation in the mean-field quasi-quark picture.
\end{abstract}

\pacs{12.38.Aw, 12.38.Mh, 12.39.-x, 25.75.Nq}
\maketitle

\section{Introduction}
\label{sec:intro}

The structure of the QCD phase diagram in the temperature ($T$) -- baryon chemical potential ($\mu_B$) plane remains one of the central open questions in modern nuclear and particle physics. Lattice QCD establishes that the QCD transition at $\mu_B=0$ is a smooth crossover at $T_c=156.5\pm1.5$~MeV~\cite{Bazavov_PLB2019,Borsanyi_Tc}. At finite $\mu_B$, effective models predict a first-order transition terminating at a critical end point (CEP)~\cite{Stephanov1999,rajagopal1998,Halasz1998}, the existence and location of which has not yet been experimentally confirmed. Locating the CEP and mapping the phase boundary are primary goals of the RHIC Beam Energy Scan (BES) program~\cite{STAR1,STAR2_muB}, which covers $\sqrt{s_{NN}}=2.4$--$200$~GeV -- the lowest energies being accessed by the HADES experiment at GSI~\cite{HADES} and by the STAR fixed-target program -- and of the forthcoming experiments at FAIR (CBM, $\sqrt{s_{NN}}\approx2.7$--$4.9$~GeV)~\cite{CBM} and NICA (MPD, $\sqrt{s_{NN}}\approx4$--$11$~GeV)~\cite{NICA}.

Event-by-event fluctuations of conserved charges --net-baryon number, net-electric charge, and net-strangeness -- provide direct experimental access to thermodynamic susceptibilities of the QCD medium~\cite{Jeon2000,Asakawa2000,Stephanov1999,Asakawa2009}. Near the CEP, the correlation length $\xi$ grows, and the third- and fourth-order cumulants of conserved charges scale as $\xi^{4.5}$ and $\xi^{7}$, respectively~\cite{Asakawa2009,Stephanov2011}, amplifying the sensitivity to critical dynamics. The STAR Collaboration has published measurements of diagonal cumulants through fourth order for net--proton and net--charge distributions over the BES energy range~\cite{19,20,STAR_BES2}. More recently, STAR reported the first measurements of off-diagonal cumulants --the covariances of net-proton and net-kaon distributions --across the BES range~\cite{STAR_offdiag}, which serve as experimental proxies for the baryon-strangeness cross-correlation $C_{BS}$. ALICE has measured net-kaon fluctuations at LHC energies~\cite{ALICE_fluct}, and BES-II~\cite{STAR_BESII} will substantially improve statistical precision, particularly at low $\sqrt{s_{NN}}$ where the signal-to-noise ratio is currently limited.

Beyond single-charge fluctuations, \emph{cross-correlations} among different conserved charges provide complementary and often more discriminating information about the nature of the thermodynamic degrees of freedom. The ratios $C_{BS}=-\chi_{BS}/\chi_{BB}$, $C_{BQ}=\chi_{BQ}/\chi_{BB}$, and $C_{QS}=-\chi_{QS}/\chi_{QQ}$ directly reflect which microscopic constituents simultaneously carry baryon number, charge, and strangeness~\cite{koch1,karsch-strange}. In a quark-gluon plasma, quarks simultaneously carry all three quantum numbers, generating characteristic inter-charge correlations that are qualitatively different from those of a hadronic resonance gas, where the quantum numbers are distributed among different particle species. These ratios are therefore sensitive phase-structure diagnostics, and being ratios of susceptibilities, they are less sensitive to the absolute system volume than individual cumulants, though finite-volume effects remain and are studied here~\cite{ejiri,karsch-strange}. In particular, $C_{BS}\to1$ for massless quarks in the QGP, while $C_{BS}\ll1$ in the hadronic phase~\cite{koch1,Majumder2006}. The connection between fluctuation observables and lattice susceptibilities has been established using Taylor-expansion methods~\cite{Allton2002,Gavai2003,Borsanyi2012latt}.

An important experimental consideration is the \emph{finite size} of the produced fireball. HBT (Hanbury Brown–Twiss) measurements place the freeze-out source radius at $R\approx2$--$6$~fm depending on centrality and collision  energy~\cite{adamova,Lisa2005,Adams2004}. Finite-volume effects limit the growth of the correlation length near the CEP, shift its location in the phase diagram, and modify the magnitude of susceptibilities~\cite{rajagopal2000,deb1,amal1,abhijit,Palhares2011}. Understanding these finite-size effects is essential for interpreting cumulant measurements from peripheral or small-system collisions.

The three-flavor PNJL model~\cite{Fukushima2004,Ratti2006,Schaefer2007} provides a well-tested, effective framework that combines chiral symmetry dynamics with Polyakov loop confinement. The underlying NJL model~\cite{Klevansky1992,Buballa2005} captures the spontaneous breaking and restoration of chiral symmetry. Extensions to six-quark ('t~Hooft determinant) interactions~\cite{tHooft1976} are well established; eight-quark interactions have been explored~\cite{deb1,saha} but their behavior at finite $\mu_B$ was not previously tested.

In the present work, we evaluate all leading-order and fourth-order mixed susceptibilities for the charge pairs $(B,S)$, $(B,Q)$, and $(Q,S)$ in six PNJL configurations (two interaction orders $\times$ three system volumes), at the \emph{physical} freeze-out conditions with strangeness neutrality and isospin constraint imposed self-consistently. Compared with our earlier work~\cite{amal1}, which studied diagonal net-charge fluctuations in the finite-volume PNJL model, the present work is the first to compute off-diagonal (cross-correlation) susceptibilities in this framework, extending the analysis to off-diagonal cross-correlators and including fourth-order mixed Taylor coefficients, and providing the first test of the eight-quark parameter set at finite $\mu_B$. The paper is organized as follows: Sec.~\ref{sec:model} introduces the model and methodology; Sec.~\ref{sec:results} presents and discusses the results; Sec.~\ref{sec:summary} summarizes the conclusions.

\section{Model and Methodology}
\label{sec:model}

\subsection{PNJL Model Lagrangian}

The three-flavor SU(3) PNJL Lagrangian density reads
\begin{equation}
\mathcal{L}=\sum_{f=u,d,s}\bar{\psi}_f(\gamma_\mu iD^\mu-m_f+\mu_f\gamma_0)\psi_f
+g_S\sum_{a=0}^{8}\bigl[(\bar\psi\lambda^a\psi)^2+(\bar\psi i\gamma_5\lambda^a\psi)^2\bigr]
-g_D\bigl[\det_{ff'}(\bar\psi_fP_L\psi_{f'})+\text{h.c.}\bigr]
+\mathcal{L}_{8q}
-\mathcal{U}'(\Phi,\bar\Phi,T),
\label{Lag}
\end{equation}
where $D^\mu=\partial^\mu-iA^\mu$ with $A^\mu=\delta^{\mu0}A^0$ couples
quarks to the background SU(3) gauge field. The chiral projectors are
$P_{L,R}=(1\mp\gamma_5)/2$. The eight-quark interaction $\mathcal{L}_{8q}$
contains scalar-type contacts with couplings $g_1$ and $g_2$~\cite{saha},
which stabilize the vacuum when the six-quark determinant interaction is
large.

The Polyakov loop background field and its charge conjugate are
$\Phi=(1/N_c)\mathrm{Tr}_c L$ and $\bar\Phi=(1/N_c)\mathrm{Tr}_c L^\dagger$,
where $L=\mathcal{P}\exp[i\int_0^\beta d\tau A_4(\mathbf{x},\tau)]$ with
$A_4=iA^0$. The effective Polyakov potential is~\cite{roessner,megias}
\begin{equation}
\frac{\mathcal{U}'(\Phi,\bar\Phi,T)}{T^4}
=-\frac{b_2(T)}{2}\Phi\bar\Phi-\frac{b_3}{6}(\Phi^3+\bar\Phi^3)
+\frac{b_4}{4}(\Phi\bar\Phi)^2-\kappa\ln J(\Phi,\bar\Phi),
\end{equation}
where $b_2(T)$ takes a polynomial or exponential form depending on the
parameter set (see Table~\ref{table1}), and
$J(\Phi,\bar\Phi)=\frac{27}{24\pi^2}\bigl[1-6\Phi\bar\Phi
+4(\Phi^3+\bar\Phi^3)-3(\Phi\bar\Phi)^2\bigr]$
is the SU(3) Vandermonde determinant factor. The parameters are collected
in Table~\ref{table1}.

\begin{table}[htb]
\centering
\caption{Model parameters. The six-quark (6q) set uses the polynomial
Polyakov form~\cite{deb1}:
$b_2(T)=a_0+a_1(T_0/T)+a_2(T_0/T)^2+a_3(T_0/T)^3$ with $a_3=-7.44$,
$b_3=0.75$, $b_4=7.5$, $\kappa=0.13$.
The eight-quark (8q) set uses the exponential form~\cite{saha}:
$b_2(T)=a_0+a_1e^{-a_2T/T_0}T_0/T$ with $b_3=0.805$, $b_4=7.555$,
$\kappa=0.1$.}
\begin{tabular}{lcccccccc}
\toprule
Model & $T_0$ & $a_0$ & $a_1$ & $a_2$ & $m_{u,d}$ & $m_s$ & $\Lambda$ &
$g_S\Lambda^2$ \\
 & (MeV) & & & & (MeV) & (MeV) & (MeV) & \\
\midrule
6q-PNJL & 190 & 6.75 & $-1.95$ & 2.625 & 5.5 & 134.76 & 631 & 3.67 \\
8q-PNJL & 175 & 6.75 & $-9.8$  & 0.26  & 5.5 & 183.47 & 637.72 & 2.914 \\
\bottomrule
\end{tabular}
\label{table1}
\end{table}

For the six-quark model~\cite{deb1}: $g_D\Lambda^5=9.33$, $g_1=g_2=0$.
The six-quark parameters reproduce physical hadronic vacuum properties
($f_\pi$, $m_\pi$, $m_K$), yield vacuum constituent quark masses
$M_u^{\rm vac}\approx264$~MeV and $M_s^{\rm vac}\approx489$~MeV, and give
$T_c\approx181$~MeV ($V\to\infty$)~\cite{deb1}.
For the eight-quark model~\cite{saha}: $g_D\Lambda^5=75.97$,
$g_1=2.193\times10^{-21}$~MeV$^{-8}$,
$g_2=-5.890\times10^{-22}$~MeV$^{-8}$.
The eight-quark parameters are obtained by reparametrizing the PNJL model
to reproduce the continuum-extrapolated lattice QCD equation of state at
$\mu_B=0$ rather than hadronic vacuum properties. As a consequence, the
vacuum constituent quark masses are substantially larger
($M_u^{\rm vac}\approx859$~MeV, $M_s^{\rm vac}\approx1038$~MeV), and the
pseudo-critical temperature is $T_c\approx162.5$~MeV
($V\to\infty$)~\cite{saha}. This reparametrization was designed for
$\mu_B=0$ thermodynamics, and its behavior at finite $\mu_B$ is studied
here for the first time.

\subsection{Gap Equations and Self-Consistent Solution}

The chiral condensates $\sigma_f=\langle\bar\psi_f\psi_f\rangle$ satisfy
the self-consistent gap equations
\begin{equation}
M_f=m_f-2g_S\sigma_f+g_D\sigma_{f+1}\sigma_{f+2}
-2g_1(\sigma_u^2+\sigma_d^2+\sigma_s^2)\sigma_f-4g_2\sigma_f^3,
\label{gap}
\end{equation}
where the flavor indices are cyclic ($u\to d\to s\to u$). The factor of 2
in front of $g_S$ arises from the standard mean-field reduction of the
four-quark interaction $g_S\sum_a[(\bar\psi\lambda^a\psi)^2+\ldots]$:
in the Hartree approximation, summing over the $N_f^2=9$ generators
$\lambda^a$ and using $\mathrm{Tr}(\lambda^a\lambda^b)=2\delta^{ab}$
yields an effective coupling $2g_S$ in the gap equation~\cite{deb1}. The Polyakov loop fields are determined from
$\partial\Omega/\partial\Phi=\partial\Omega/\partial\bar\Phi=0$. The
thermodynamic potential is $\Omega=\mathcal{U}'+V_{\rm cond}+\Omega_{\rm th}$,
where the condensate potential $V_{\rm cond}$ satisfies the stationarity rule
$V_{\rm cond}=\sum_n(n{-}1)U_n$ with $U$ defined by $M_f=m_f-\partial U/\partial\sigma_f$.
Numerically verified to satisfy $\partial\Omega/\partial\sigma_f=0$ at the gap solution
(residual $<10^{-7}$). The parameter set of Ref.~\cite{deb1} yields
vacuum constituent masses $M_u^{\rm vac}\approx264$~MeV and $M_s^{\rm vac}\approx489$~MeV
in this convention (see Table~I of Ref.~\cite{deb1}).

The cross-correlators $C_{XY}$ are defined as the quasi-particle susceptibilities
at fixed mean field: the thermal pressure $P_{\rm th}$ is evaluated at the
self-consistently solved condensate $\sigma_f(\mu_B,\mu_Q,\mu_S)$, and
$\chi_{XY}=\partial^2 P_{\rm th}/\partial\mu_X\partial\mu_Y$ is taken
at fixed $\sigma_f$ (not re-solving the gap equation at displaced chemical potentials).
This measures the response of the \emph{thermal quasi-quark gas} at fixed condensate;
it omits the mean-field response $\partial\sigma_f/\partial\mu_X$ and therefore
cannot capture critical enhancement near the CEP~\cite{Sasaki2007}.
The full susceptibility including the mean-field response satisfies~\cite{Sasaki2007}
$\chi^{\rm full}_{XX}=\chi^{\rm fixed}_{XX}+\sum_{ij}(\partial^2\Omega/\partial\mu_X\partial\phi_i)(H^{-1})_{ij}(\partial^2\Omega/\partial\mu_X\partial\phi_j)\geq\chi^{\rm fixed}_{XX}$
for the \emph{diagonal} susceptibilities (where $H$ is the Hessian in the mean fields $\phi_i$),
so $\chi^{\rm fixed}_{XX}\leq\chi^{\rm full}_{XX}$; the off-diagonal susceptibilities
$\chi_{XY}$ ($X\neq Y$) and their ratios $C_{XY}$ have no such definite ordering.
The fixed-condensate approach is self-consistent: $n_B=-\partial P_{\rm th}/\partial\mu_B$
agrees with the baryon density from the distribution functions to $0.003\%$,
and the values reported here should be interpreted as predictions of the mean-field
quasi-quark gas rather than as the full model susceptibilities including
chiral-fluctuation contributions.

The full thermodynamic potential contains in addition the vacuum (Dirac-sea) contribution and the thermal part:
\begin{align}
\Omega_{\rm th} &= -2N_c\sum_{f}\int_\lambda^\Lambda
\frac{d^3p}{(2\pi)^3}\,E_f \nonumber\\
&\quad -2T \sum_{f}\int_\lambda^\Lambda
\frac{d^3p}{(2\pi)^3}\Bigl[
\ln\bigl(1+3\Phi e^{-(E_f-\mu_f)/T}+3\bar\Phi e^{-2(E_f-\mu_f)/T}
+e^{-3(E_f-\mu_f)/T}\bigr)\nonumber\\
&\qquad\quad+\ln\bigl(1+3\bar\Phi e^{-(E_f+\mu_f)/T}+3\Phi e^{-2(E_f+\mu_f)/T}
+e^{-3(E_f+\mu_f)/T}\bigr)\Bigr].
\end{align}
The first line is the Dirac-sea (vacuum) term that drives chiral symmetry
breaking. The prefactor of the thermal logs is $-2T$ (for two spin states);
color ($N_c=3$) is already encoded in the $3\Phi$, $3\bar\Phi$, and
$e^{-3x}$ structure of the logarithms and is \emph{not} an additional
overall factor.
Here $E_f=\sqrt{p^2+M_f^2}$ and $\mu_f=\mu_B/3+Q_f\mu_Q+S_f\mu_S$
are the quasi-quark energy and flavor chemical potential. The logarithmic factors encode the
modified Fermi-Dirac distributions for colored quasi-quarks in the
presence of a background Polyakov loop, with $\Phi$ coupling to quarks
and $\bar\Phi$ to antiquarks~\cite{roessner,deb1}. The full set of
equations is solved by an alternating self-consistent iteration
procedure to a tolerance of $10^{-9}$ in all fields.

\subsection{Finite-Volume Implementation}

Anti-periodic boundary conditions (APBCs) for quarks in a cubic box of
side $R$ discretize the momenta as $p_n=(2n+1)\pi/R$. Following the
established IR-cutoff approximation~\cite{deb1,amal1,abhijit}, we replace
the discrete sum by a continuous integral with a lower infrared limit
\begin{equation}
\lambda=\frac{\pi\hbar c}{R},
\end{equation}
representing the smallest momentum mode in the box. We consider $R=2$~fm
($\lambda\approx310$~MeV), $R=4$~fm ($\lambda\approx155$~MeV), and
$V\to\infty$ ($\lambda\to0$), giving six PNJL configurations in total.

The observables computed here are dimensionless \emph{ratios} of mixed to
diagonal susceptibilities $C_{XY}=\chi_{XY}/\chi_{XX}$; volume-dependent
prefactors cancel exactly in these ratios~\cite{amal1}. The same IR-cutoff approach has been used in
prior finite-volume PNJL studies of diagonal cumulants~\cite{deb1,amal1,abhijit};
here we apply it for the first time to off-diagonal cross-correlators.

The pseudo-critical temperatures $T_c$ for the two parameter sets are listed
in Table~\ref{table3}. At all BES freeze-out temperatures ($T_{\rm f.o.}\leq166$~MeV),
the 8q configurations remain deeply confined ($\Phi\approx0$, $M_u\approx540$--$860$~MeV).
This is a consequence of the reparametrization: the 8q set was fitted to
lattice QCD thermodynamics at $\mu_B=0$ rather than to hadronic vacuum masses,
and its behavior at finite $\mu_B$ had not been tested previously.

\begin{table}[htb]
\centering
\caption{Pseudo-critical temperatures $T_c$ (MeV) at $\mu_B=0$ for all
six PNJL configurations~\cite{deb1,saha}.}
\begin{tabular}{lccc}
\toprule
Model & $R=2$~fm & $R=4$~fm & $V\to\infty$ \\
\midrule
6q-PNJL & 160 & 174 & 181 \\
8q-PNJL & $\sim$150 & $\sim$157 & $\sim$163 \\
\bottomrule
\end{tabular}
\label{table3}
\end{table}

\subsection{Physical Freeze-Out Conditions and Susceptibilities}

The chemical freeze-out is parametrized by Cleymans~et~al.~\cite{cleymans,Andronic2006}:
\begin{equation}
\mu_B(\sqrt{s_{NN}})=\frac{1308}{1+0.273\sqrt{s_{NN}}}\;\text{MeV},\quad
T_{\rm f.o.}=166-0.139\times10^{-3}\mu_B^2-0.053\times10^{-9}\mu_B^4\;\text{MeV}.
\label{fo}
\end{equation}
The freeze-out temperatures and baryon chemical potentials at the eleven
BES energies studied are listed in Table~\ref{tab:fo}.

\begin{table}[htb]
\centering
\caption{Chemical freeze-out parameters at eleven BES energies.
$\mu_Q^*$ and $\mu_S^*$ are the isospin and strangeness chemical potentials
determined self-consistently from $n_Q/n_B=0.4$ and $n_S=0$.}
\begin{tabular}{lcrrrr}
\toprule
$\sqrt{s_{NN}}$ (GeV) & Experiment & $\mu_B$ (MeV) & $T_{\rm f.o.}$ (MeV) &
$\mu_Q^*$ (MeV) & $\mu_S^*$ (MeV) \\
\midrule
2.4  & HADES/GSI   & 790 & 58.5  & $-7$  & 266 \\
3.0  & STAR-FXT    & 719 & 80.0  & $-10$ & 243 \\
7.7  & RHIC BES-I  & 422 & 139.6 & $-13$ & 145 \\
11.5 & RHIC BES-I  & 316 & 151.6 & $-12$ & 109 \\
14.5 & RHIC BES-I  & 264 & 156.1 & $-10$ & 91  \\
19.6 & RHIC BES-I  & 206 & 160.0 & $-8$  & 71  \\
27.0 & RHIC BES-I  & 156 & 162.6 & $-7$  & 54  \\
39.0 & RHIC BES-I  & 112 & 164.2 & $-5$  & 39  \\
62.4 & RHIC BES-I  &  73 & 165.3 & $-3$  & 25  \\
130  & RHIC        &  36 & 165.8 & $-2$  & 13  \\
200  & RHIC        &  24 & 165.9 & $-1$  & 8   \\
\bottomrule
\end{tabular}
\label{tab:fo}
\end{table}

For given $(T,\mu_B)$, the strangeness chemical potential $\mu_S$ and
isospin chemical potential $\mu_Q$ are determined self-consistently from
\begin{equation}
n_S(T,\mu_B,\mu_Q,\mu_S)=0,\qquad
n_Q(T,\mu_B,\mu_Q,\mu_S)=0.4\,n_B(T,\mu_B,\mu_Q,\mu_S),
\label{neutrality}
\end{equation}
solved by alternating one-dimensional root-finding (Brent's method).
Typical results are $\mu_Q\approx-(5\text{--}13)$~MeV and
$\mu_S\approx\mu_B/3.1$ (Table~\ref{tab:fo}).

Mixed susceptibilities are extracted from a Taylor expansion of the
\emph{thermal} pressure $P_{\rm th}=P-P_{\rm vac}$ around the physical
freeze-out point $(T_{\rm f.o.},\mu_B,\mu_Q^*,\mu_S^*)$:
\begin{equation}
c^{XY}_{mn}=\frac{1}{m!\,n!}\,
\frac{\partial^{m+n}(P_{\rm th}/T^4)}
{\partial(\mu_X/T)^m\,\partial(\mu_Y/T)^n}\Bigg|_{\rm f.o.},
\label{eq:taylor}
\end{equation}
computed by central finite differences with step $h=10$~MeV in each
chemical potential~\cite{Allton2002,Gavai2003}. Convergence was verified
with $h=5$ and $2.5$~MeV for the leading-order ratios ($<0.1\%$ change)
and for the fourth-order ratios at $\sqrt{s_{NN}}\geq7.7$~GeV ($<1\%$
change). At $\sqrt{s_{NN}}=2.4$ and $3$~GeV, neither the truncation error
(large $h$) nor the numerical noise (small $h$) has been demonstrated to
be under control for the fourth-order BS and QS coefficients. At the two lowest energies ($\sqrt{s_{NN}}=2.4$ and $3$~GeV,
$T_{\rm f.o.}=58.5$ and $80$~MeV), the fourth-order coefficients are
$\mathcal{O}(10^{-5})$ for BS and QS correlators. The estimated
finite-difference noise at $h=10$~MeV is $\sim10^{-9}/(h/T)^4\approx10^{-6}$,
giving signal-to-noise ratios of $7$--$17$ for $c_{103}$ and $c_{202}$
(panels b and c of Figs.~\ref{BS_Correlation} and~\ref{QS_Correlation})
and $1$--$9$ for $c_{301}$ (panel d) across the 6q configurations at
$2.4$~GeV. The BQ fourth-order coefficients (c130, c220, c310) are
$\mathcal{O}(10^{-3})$, giving signal-to-noise $>700$ at $h=10$~MeV even
at $2.4$~GeV. All fourth-order points are retained in the figures.
At $\sqrt{s_{NN}}=2.4$ and $3$~GeV, neither the truncation error nor the
finite-difference noise is fully under control, so all fourth-order results
at these two energies should be treated as indicative only.
The BQ fourth-order coefficients are well above noise ($>700$) at all energies
and are reliable throughout. For the BS and QS correlators, the signal-to-noise
ratio is $7$--$17$ for panels~(b)--(c) and $1$--$2$ for panel~(d) at $2.4$~GeV,
but convergence of the truncated finite-difference scheme has not been verified
at these lowest energies; results at $\sqrt{s_{NN}}\geq7.7$~GeV are reliable.

The vacuum pressure $P_{\rm vac}=\Omega(T{=}0,\mu{=}0)$ is the zero-point
energy of the condensed vacuum and is subtracted from $P$ so that only
the thermal excess contributes to the susceptibilities.

The displayed observables are
\begin{align}
C_{BS}&=-\chi_{BS}/\chi_{BB},\label{CBS}\\
C_{BQ}&=+\chi_{BQ}/\chi_{BB},\label{CBQ}\\
C_{QS}&=-\chi_{QS}/\chi_{QQ},\label{CQS}
\end{align}
and their fourth-order counterparts $\pm c^{mn}_{XY}/c^{(2)}_X$. The sign conventions follow directly from the quantum numbers.
An $s$ quark carries $B=1/3$ and $S=-1$, giving $B_s\cdot S_s = -1/3<0$,
so $\chi_{BS}=\partial^2 P/(\partial\mu_B\,\partial\mu_S)<0$ and
$C_{BS}=-\chi_{BS}/\chi_{BB}>0$, rising from zero at low $T$ toward
unity for massless quarks in the QGP~\cite{koch1,Majumder2006}.
An $s$ quark carries $Q=-1/3$ and $S=-1$, giving $Q_s\cdot S_s=+1/3>0$,
so $\chi_{QS}>0$ and $C_{QS}<0$. Baryon number and electric charge are
positively correlated ($\chi_{BQ}>0$) so $C_{BQ}>0$.
Here $c^{(2)}_B = \chi_{BB}/2$ due to the $1/2!$ factorial in the Taylor
definition (Eq.~\ref{eq:taylor}), so we compute
$C_{XY}=c^{11}_{XY}/(2\,c^{(2)}_X)=\chi_{XY}/\chi_{XX}$,
consistent with the convention of Ref.~\cite{koch1}.

\section{Results and Discussion}
\label{sec:results}

Figures~\ref{QS_Correlation}--\ref{BS_Correlation} present the
leading-order and fourth-order cross-correlation ratios for all reliable
configurations, compared with an HRG model (Boltzmann approximation,
this work)~\cite{Huovinen2010,Andronic2018,koch1}
(black dashed) evaluated under the \emph{same} strangeness-neutrality and
isospin constraints. The HRG includes all mesons and baryons listed in the
Particle Data Group tables up to a mass of $\approx2$~GeV (pions, kaons,
$\eta$, $\rho$, $\omega$, $\phi$, $K^*$, $a_1$, nucleons, $\Delta$,
$\Lambda$, $\Sigma$, $\Xi$, $\Omega$, and their resonances)~\cite{Huovinen2010,Andronic2018},
with comparison bands available only for
$T\geq140$~MeV ($\sqrt{s_{NN}}\gtrsim7.7$~GeV).
Two comparison bands are shown: Bazavov~et~al.~\cite{Bazavov3,Bazavov2014}
(HotQCD lattice QCD at $\mu_B=0$, gray) for all three correlators, and
Karsch~\&~Redlich~\cite{karsch-strange} (green, panel~(a) of
Fig.~\ref{QS_Correlation} only) which is an HRG-based model estimate of
$C_{QS}$ at $\mu_B=0$. We caution that all $\mu_B=0$ comparison data are
computed as functions of $T$, while our PNJL results are evaluated at the
physical finite-$\mu_B$ freeze-out points; the comparison is therefore
\emph{not} like-for-like but serves as a consistency check at high energies
where $\mu_B\ll T$.

The abscissa is on a logarithmic scale. Solid curves with filled markers
denote 6q-PNJL configurations ($R=2$~fm: red circles; $R=4$~fm: blue
triangles; $V\to\infty$: purple open squares). All eight-quark configurations
are excluded from Figs.~\ref{QS_Correlation}--\ref{BS_Correlation}: the
8q parameter set exhibits deep confinement at all BES freeze-out temperatures
($c_2^B < 5\times10^{-4}$ for 8q, $R=4$~fm and $V\to\infty$; $C_{BQ}\approx0.35$
inconsistent with the low-energy limit for 8q, $R=2$~fm), and its CEP
temperatures coincide with the 6q values to within 0.1~MeV despite very
different Polyakov potentials; these failures indicate that the 8q reparametrization
at finite $\mu_B$ is unreliable. The 8q phase boundaries are shown in
Fig.~\ref{tc-mub}.

The closest available experimental proxy for $C_{BS}$ is the STAR observable
$C_{p,k}=\sigma^{1,1}_{p,k}/\sigma^2_k$~\cite{STAR_offdiag} --the
covariance of net-proton and net-kaon multiplicity distributions normalized
by the net-kaon variance. Notably, $C_{p,k}$ shows the \emph{opposite}
energy trend to our thermodynamic $C_{BS}$: it is positive at low
$\sqrt{s_{NN}}$ and becomes negative at top RHIC energy. This sign reversal
is dominated by associated production ($NN\to N\Lambda K^+$,
yielding correlated proton and $K^+$ in the same event) --which induces a positive net-proton--net-kaon
correlation at low collision energies entirely unrelated to the thermodynamic
baryon-strangeness susceptibility~\cite{STAR_offdiag}. A direct quantitative
comparison between $C_{p,k}$ and $C_{BS}$ therefore requires corrections
for (i) incomplete baryon coverage (net-$p$ captures $\approx50\%$ of
net-$B$ at midrapidity), (ii) partial strangeness coverage (net-$K^\pm$
captures $\approx60\%$ of net-$S$), and (iii) rapidity acceptance. These
corrections are model-dependent and are planned for a dedicated future study.

\subsection{Charge-Strangeness Correlations}

The charge-strangeness ratio $C_{QS}=-\chi_{QS}/\chi_{QQ}$ reflects the
degree to which electric charge and strangeness are correlated in the medium.
In both phases $\chi_{QS}>0$ (kaons carry same-sign $Q$ and $S$; $s$ quarks
give $Q_s S_s = (-1/3)(-1) > 0$); so $C_{QS}<0$ throughout.

The \emph{magnitude} of $C_{QS}$ differs between phases and grows with
temperature. For massless $u$,$d$,$s$ quarks in the QGP,
$\chi_{QS}/\chi_{QQ}=(1/3)\chi_s/\sum_f Q_f^2\chi_f=(1/3)/(2/3)=1/2$,
so $C_{QS}\to-1/2$~\cite{koch1}. In the hadronic phase, $\chi_{QQ}$ is
dominated by pions and protons (which carry charge but no strangeness),
so $\chi_{QS}\ll\chi_{QQ}$ and $|C_{QS}|\ll1$; our HRG gives
$C_{QS}\approx-0.14$ at $T\approx140$~MeV, rising to $\approx-0.24$ near
$T\approx166$~MeV. The lattice QCD band deepens monotonically with $T$
below $T_c$ as kaon and strange-baryon contributions grow, and approaches
$-0.5$ above $T_c$ as the system transitions to the quark phase.
Thus $|C_{QS}|$ \emph{grows} from the hadronic phase value ($\approx0.1$--$0.3$)
toward the QGP value ($0.5$)~\cite{karsch-strange} as temperature increases
through the crossover.

In the PNJL mean-field model, there are no explicit mesonic or baryonic
degrees of freedom; $C_{QS}$ measures the charge-strangeness correlation
within the quasi-quark gas. The Polyakov loop $\Phi\leq0.08$ remains small
throughout the BES freeze-out range for all 6q configurations, indicating
that the system stays in a quasi-confined phase and $|C_{QS}|$ deepens
monotonically as more strange quasi-quarks are thermally excited with
increasing $T_{\rm f.o.}$.

\begin{figure*}[htb]
\centering
\includegraphics[width=\textwidth]{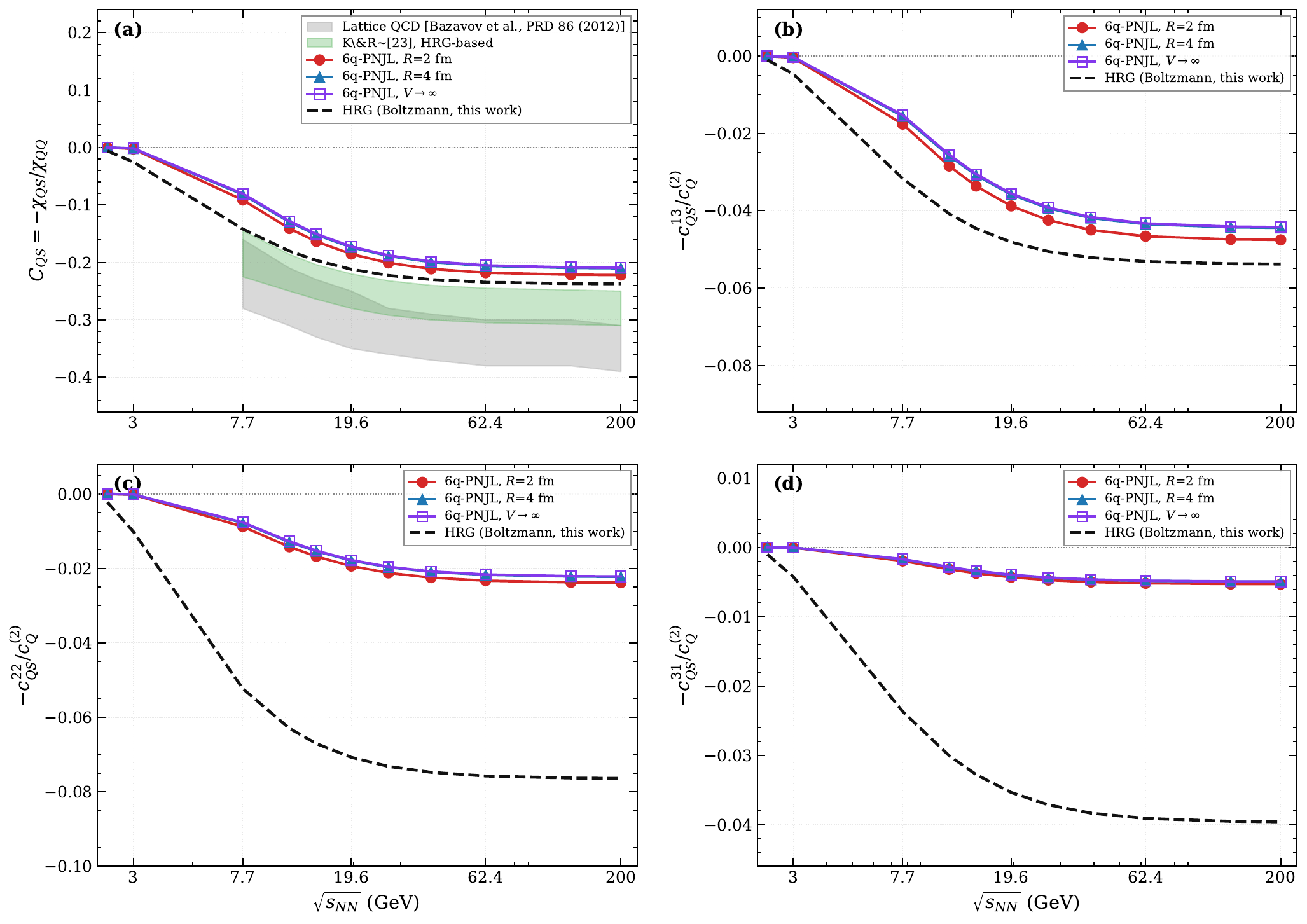}
\caption{(Color online) Charge-strangeness cross-correlation ratios as a
function of $\sqrt{s_{NN}}$ along the chemical freeze-out curve.
Panel~(a): $C_{QS}=-\chi_{QS}/\chi_{QQ}$; panels~(b)--(d): fourth-order
ratios $-c^{13}_{QS}/c^{(2)}_Q$, $-c^{22}_{QS}/c^{(2)}_Q$,
$-c^{31}_{QS}/c^{(2)}_Q$.
Solid curves: 6q-PNJL ($R=2$~fm: red circles; $R=4$~fm: blue triangles;
$V\to\infty$: purple open squares). All 8q configurations excluded from
susceptibility ratio plots (see text).
Black dashed: HRG (Boltzmann approximation, this work)~\cite{Huovinen2010,Andronic2018}
evaluated under identical strangeness-neutrality and isospin constraints.
Gray band: lattice QCD at $\mu_B=0$, Bazavov~et~al.~\cite{Bazavov3,Bazavov2014};
green band: HRG-based estimate, Karsch~\&~Redlich~\cite{karsch-strange}.}
\label{QS_Correlation}
\end{figure*}

Figure~\ref{QS_Correlation} shows $C_{QS}$ [panel~(a)] negative throughout
the BES range, consistent with $\chi_{QS}>0$ in both phases. For the
six-quark cases, $|C_{QS}|$ deepens monotonically from
$C_{QS}\approx-0.0001$ at $\sqrt{s_{NN}}=2.4$~GeV (where $T_{\rm
f.o.}=58.5$~MeV, far below $T_c$, so strangeness excitation is
exponentially suppressed) to $C_{QS}\approx-0.209$--$-0.222$ at $200$~GeV
(where $T_{\rm f.o.}=165.9$~MeV, near $T_c$, so the quasi-quark gas
becomes thermally active). The three 6q configurations ($R=2$~fm, $R=4$~fm,
$V\to\infty$) overlap closely at all energies, confirming that
charge-strangeness correlations are insensitive to the infrared cutoff —
unlike the baryon-strangeness correlations discussed below.

The HRG prediction (black dashed, evaluated under the same constraints)
deepens more steeply, from $C_{QS}\approx-0.006$ at $2.4$~GeV to
$\approx-0.24$ at $200$~GeV, because the hadronic resonance gas includes
the full strange-meson spectrum (kaons, $K^*$, $\phi$, etc.) whereas the
PNJL mean field suppresses strangeness excitation below $T_c$. The lattice QCD band (Bazavov~et~al.~\cite{Bazavov3,Bazavov2014}, gray)
spans $C_{QS}\approx(-0.16,\,-0.28)$ at $7.7$~GeV, deepening to
$\approx(-0.31,\,-0.39)$ at $200$~GeV. The HRG-based estimate of
Karsch~\&~Redlich~\cite{karsch-strange} (green band) is slightly less
negative at $\sqrt{s_{NN}}\lesssim14$~GeV, reflecting differences in the
strange resonance content assumed. Both comparison bands lie well below
the PNJL predictions at high energies, clearly demonstrating the
strangeness suppression in the PNJL mean field relative to both the
full hadronic spectrum and the continuum QCD result.

The fourth-order QS ratios [panels~(b)--(d)] are all negative and smooth:
$-c^{13}_{QS}/c^{(2)}_Q$ deepens to $\approx-0.044$--$-0.048$ at $200$~GeV for the
6q cases [panel~(b)]; $-c^{22}_{QS}/c^{(2)}_Q$ reaches $\approx-0.022$--$-0.024$
[panel~(c)]; and $-c^{31}_{QS}/c^{(2)}_Q$ is small
($\approx-0.005$ to $-0.006$) [panel~(d)]. These higher-order ratios probe
the nonlinear response of the strangeness-charge correlator to variations in
the chemical potentials.

\subsection{Baryon-Charge Correlations}

The baryon-charge ratio $C_{BQ}=\chi_{BQ}/\chi_{BB}$ reflects the degree
to which baryon number and electric charge are carried by the same
constituents. In the QGP, $u$ quarks ($B=1/3$, $Q=+2/3$) contribute
positively while $d$ and $s$ quarks ($B=1/3$, $Q=-1/3$) contribute
negatively; under strangeness neutrality and the isospin constraint
$n_Q/n_B=0.4$, one expects $C_{BQ}$ to reflect the net positive
charge-to-baryon ratio set by the initial nuclear composition. In the PNJL
mean-field framework, the relevant degrees of freedom are massive quasi-quarks
rather than free quarks or hadrons; the correlation structure reflects the
flavor composition of the quasi-quark gas and its evolution from a
baryon-dominated state at low energy to a thermally activated quasi-QGP near
$T_c$.

A key model-independent limit provides a consistency check: in the
baryon-dominated Boltzmann regime ($\mu_B\gg T$), the susceptibility ratio
reduces to the macroscopic charge-to-baryon ratio,
$C_{BQ}=\chi_{BQ}/\chi_{BB}\to n_Q/n_B=0.4$. This follows because, when
single-baryon contributions dominate the partition function, every unit of
baryon number carries a fixed electric charge determined by the isospin
content of the initial nuclei (proton fraction $Z/A\approx0.4$ for
Au+Au)~\cite{koch1}.

\begin{figure*}[htb]
\centering
\includegraphics[width=\textwidth]{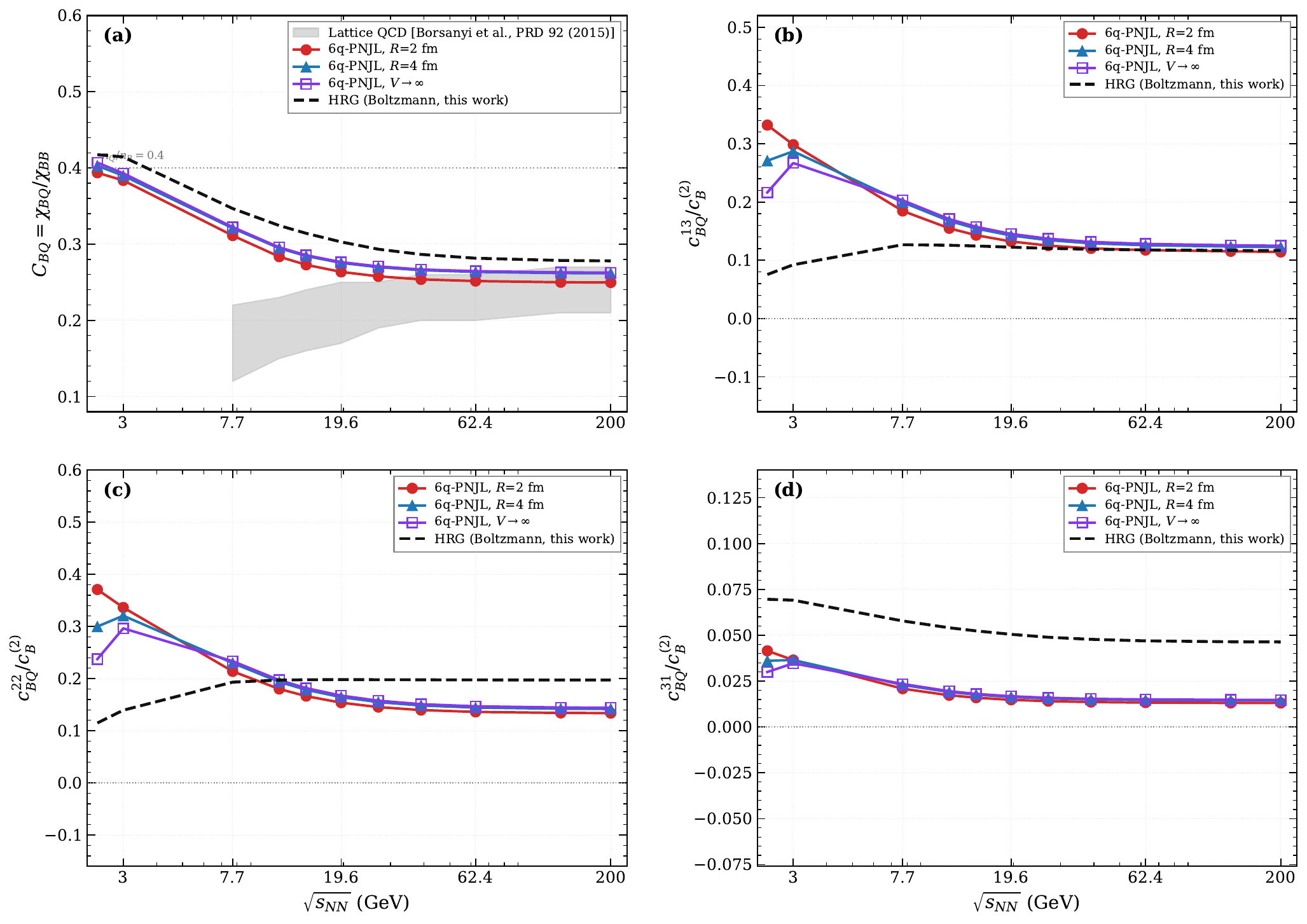}
\caption{(Color online) Baryon-charge cross-correlation ratios as a function
of $\sqrt{s_{NN}}$. Panel~(a): $C_{BQ}=\chi_{BQ}/\chi_{BB}$; panels~(b)--(d):
fourth-order ratios $c^{13}_{BQ}/c^{(2)}_B$, $c^{22}_{BQ}/c^{(2)}_B$,
$c^{31}_{BQ}/c^{(2)}_B$.
Symbols and colors as in Fig.~\ref{QS_Correlation}.
Gray band in panel~(a): lattice QCD at $\mu_B=0$,
Borsanyi~et~al.~\cite{borsanyi}. The horizontal dotted line in panel~(a)
at $C_{BQ}=0.4$ marks the model-independent low-energy limit.}
\label{BQ_Correlation}
\end{figure*}

Figure~\ref{BQ_Correlation} shows $C_{BQ}$ [panel~(a)] positive and
monotonically decreasing with $\sqrt{s_{NN}}$ for all configurations.
The six-quark configurations give $C_{BQ}\approx0.39$ ($R=2$~fm) to
$0.41$ ($V\to\infty$) at $\sqrt{s_{NN}}=2.4$~GeV ($\mu_B/T\approx13.5$),
all within $\approx2\%$--$3\%$ of the model-independent limit of $0.4$.
All three 6q configurations give $C_{BQ}$ within $2$--$3\%$ of the
model-independent limit $n_Q/n_B=0.4$ at $2.4$~GeV, a consistency check
confirming the numerical implementation. The $R=4$~fm and $V\to\infty$ configurations
give $C_{BQ}$ slightly above $0.4$ because their low-momentum Fermi-sea modes
drive $\chi_{BQ}$ above $\chi_{BB}\times0.4$; for $R=2$~fm at $2.4$~GeV,
$M_u\approx61$~MeV, $\mu_q=263$~MeV, $\lambda\approx310$~MeV removes the
entire Fermi sea, leaving $C_{BQ}$ slightly below $0.4$ ($\approx0.39$). With
increasing $\sqrt{s_{NN}}$, $C_{BQ}$ decreases smoothly toward
$\approx0.25$--$0.26$ at $200$~GeV as the strangeness content of the
medium grows and the charge-to-baryon balance shifts from baryon-dominated
to quasi-quark-dominated.

The HRG prediction ($C_{BQ}\approx0.28$ at $200$~GeV) is above the PNJL
results at all energies; at $200$~GeV our PNJL values ($\approx0.25$--$0.26$)
sit at the upper edge of the lattice QCD band (Borsanyi~et~al.~\cite{borsanyi},
$0.21$--$0.27$ at $\mu_B=0$). The comparison is not like-for-like since the
lattice is at $\mu_B=0$ while our results are at finite $\mu_B$ with the
nuclear isospin constraint; at $\mu_B=0$ the $C_{BQ}$ limit is not
fixed by nuclear composition.

The fourth-order BQ ratios [panels~(b)--(d)] are all positive and
decrease monotonically with $\sqrt{s_{NN}}$. The ratio
$c^{13}_{BQ}/c^{(2)}_B$ [panel~(b)] falls from $\approx0.20$ at $7.7$~GeV
to $\approx0.13$ at $200$~GeV, reflecting the flattening of the BQ
correlator's charge-chemical-potential curvature as the medium approaches
the quasi-quark gas regime. The ratio $c^{22}_{BQ}/c^{(2)}_B$
[panel~(c)] falls from $\approx0.23$ at $7.7$~GeV to $\approx0.14$ at
$200$~GeV, encoding the cross-curvature of the pressure in the baryon and
charge chemical potentials simultaneously. The ratio $c^{31}_{BQ}/c^{(2)}_B$
[panel~(d)] is small ($\approx0.014$--$0.023$ across the BES range).

\subsection{Baryon-Strangeness Correlations}

The baryon-strangeness ratio $C_{BS}=-\chi_{BS}/\chi_{BB}$ is one of the
most physically transparent probes of the QCD phase transition~\cite{koch1}.
In a quark-gluon plasma of massless $u$, $d$, $s$ quarks, strangeness is
exclusively carried by $s$ quarks --each with $B=1/3$ and $S=-1$ —
giving $C_{BS}\to1$. In the hadronic phase, strangeness and baryon number
are distributed differently: kaons carry $S=\pm1$ but $B=0$, while nucleons
carry $B=1$ but $S=0$; hyperons carry both but are suppressed at low
temperature. As a result, $C_{BS}\ll1$ deep in the hadronic phase and rises
toward unity as the system approaches deconfinement. In the PNJL mean-field
model, there are no explicit mesonic or baryonic degrees of freedom; instead,
$C_{BS}$ measures the baryon-strangeness correlation within the thermally
active quasi-quark gas, which rises from near zero at low $T$ as the
strangeness-carrying strange quasi-quarks become thermally excited near $T_c$.

\begin{figure*}[htb]
\centering
\includegraphics[width=\textwidth]{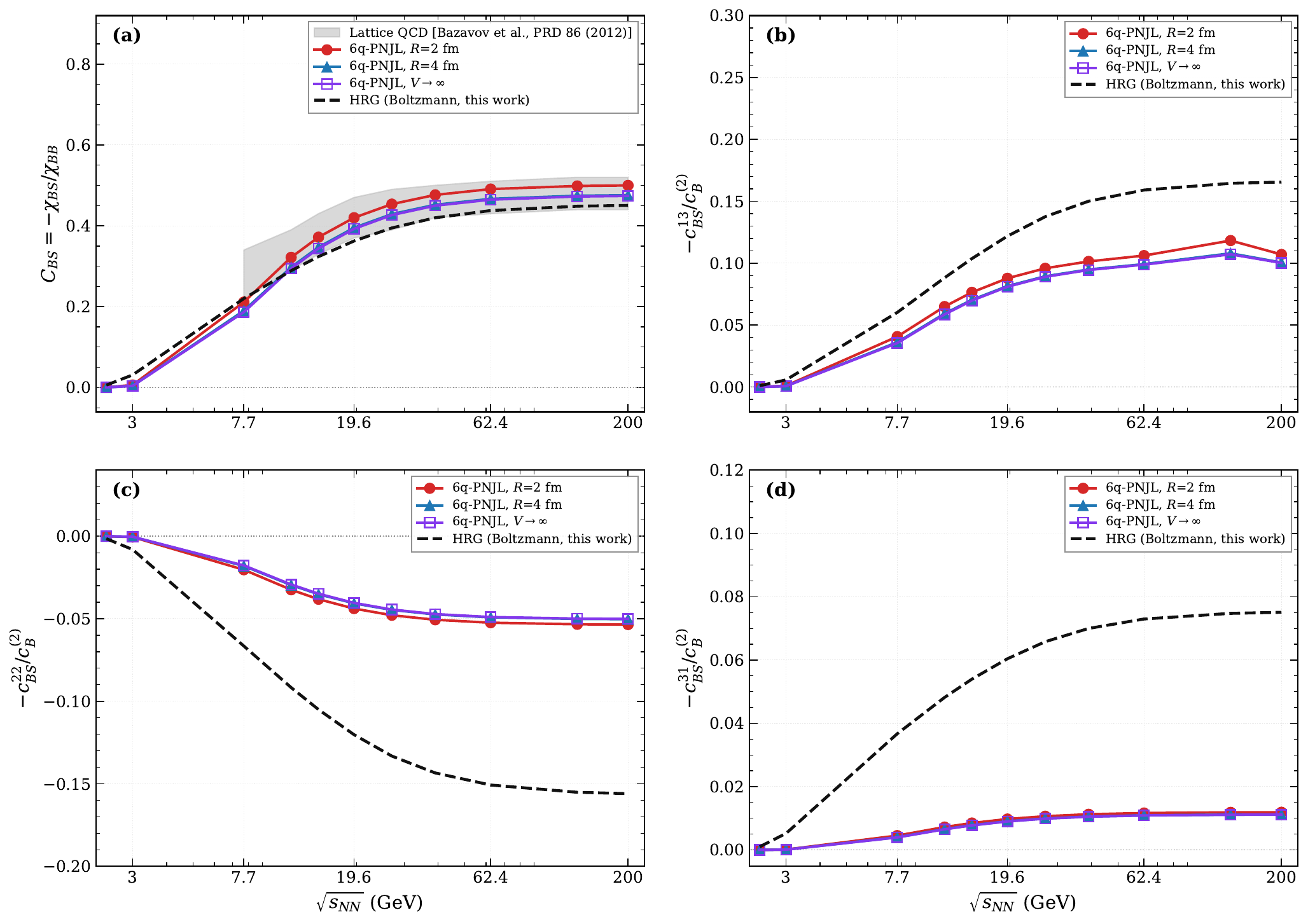}
\caption{(Color online) Baryon-strangeness cross-correlation ratios as a
function of $\sqrt{s_{NN}}$. Panel~(a): $C_{BS}=-\chi_{BS}/\chi_{BB}$;
panels~(b)--(d): fourth-order ratios $-c^{13}_{BS}/c^{(2)}_B$,
$-c^{22}_{BS}/c^{(2)}_B$, $-c^{31}_{BS}/c^{(2)}_B$.
Symbols and colors as in Fig.~\ref{QS_Correlation}.
Gray band in panel~(a): lattice QCD at $\mu_B=0$,
Bazavov~et~al.~\cite{Bazavov3,Bazavov2014}.
Panel~(a) rises monotonically; the volume spread is
$\Delta C_{BS}\approx0.025$ at $\sqrt{s_{NN}}=7.7$~GeV and
$\approx0.026$ at $200$~GeV.
The fourth-order ratios in panels~(b)--(d) grow in magnitude from low energies
and saturate near $130$~GeV; panel~(b) shows a slight decrease above $130$~GeV.
The STAR experimental proxy $C_{p,k}=\sigma^{1,1}_{p,k}/\sigma^2_k$
\cite{STAR_offdiag} shows an opposite energy trend due to $\Lambda$
associated production (see text); a direct comparison requires
acceptance and baryon/strangeness coverage corrections.}
\label{BS_Correlation}
\end{figure*}

Figure~\ref{BS_Correlation} shows the four baryon-strangeness ratios.
Panel~(a) displays $C_{BS}$ across the full BES range. All four PNJL
configurations start near zero at $\sqrt{s_{NN}}=2.4$~GeV
($T_{\rm f.o.}=58.5$~MeV, $\mu_B=790$~MeV) --where the system is deeply
confined and $s$ quarks are thermally suppressed --and rise
monotonically with increasing $\sqrt{s_{NN}}$ as the freeze-out temperature
climbs toward $T_c$. The three 6q configurations are well separated:
at $\sqrt{s_{NN}}=7.7$~GeV, $C_{BS}(R{=}2\text{ fm})\approx0.211$,
$C_{BS}(R{=}4\text{ fm})\approx0.190$, and
$C_{BS}(V{\to}\infty)\approx0.187$, a spread of $\approx0.025$. The ordering
$R=2$~fm $>$ $R=4$~fm $>$ $V\to\infty$ reflects the IR cutoff $\lambda=310$~MeV
at $R=2$~fm removing low-momentum \emph{non-strange} quasi-quark modes from
$\chi_{BB}$ while leaving $\chi_{BS}$ (from strange baryons) relatively less
affected, thereby increasing the ratio $C_{BS}=-\chi_{BS}/\chi_{BB}$.
The volume spread remains nearly constant ($\approx0.026$ at $200$~GeV),
confirming that the IR cutoff effect on $\chi_{BB}$ persists throughout the BES range. At $200$~GeV, all 6q configurations saturate
at $C_{BS}\approx0.47$--$0.50$, comparable to half the QGP limit ($C_{BS}\to1$ for massless quarks).

The Polyakov loop $\Phi$ provides the most direct measure of deconfinement.
Along the freeze-out curve, $\Phi$ remains very small for all 6q configurations:
$\Phi\leq0.08$ for 6q-$R=2$~fm and even smaller for the larger-volume cases.
This holds even for 6q-$R=2$~fm at $\sqrt{s_{NN}}\geq19.6$~GeV, where
$T_{\rm f.o.}=160$--$166$~MeV exceeds the chiral pseudo-critical temperature
$T_c\approx160$~MeV of that system. The near-zero Polyakov loop confirms that
the system remains in a quasi-confined phase ($\Phi\ll1$) throughout the
entire BES range. Notably, $M_u\approx61$--$79$~MeV along the 6q-$R=2$~fm
freeze-out curve --much smaller than the vacuum value
$M_u^{\rm vac}\approx264$~MeV --indicating near-chiral restoration at
finite $(T,\mu_B)$ even though $\Phi\approx0.07$ (confinement). This
coexistence of near-zero $M_u$ with near-zero $\Phi$ reflects the
mean-field suppression of both order parameters simultaneously at high $T$
and $\mu_B$. At $\sqrt{s_{NN}}=2.4$~GeV, the Fermi momentum
$p_F=\sqrt{\mu_q^2-M_u^2}\approx256$~MeV falls below $\lambda=310$~MeV,
so the IR cutoff removes the entire Fermi sea; $C_{BQ}$ is therefore close
to $0.4$ not because the Boltzmann limit applies, but because the low-momentum
quasi-quark modes that drive $C_{BQ}$ above $0.4$ are excluded by the cutoff.
An IR cutoff $\lambda$ larger than both $M_u$ and $p_F$ is outside the
usual regime of validity of the continuous-integral approximation;
results for $R=2$~fm at $\sqrt{s_{NN}}\leq7.7$~GeV should be interpreted
with this limitation in mind. All six-quark $C_{BS}$ curves rise
\emph{monotonically} and no non-monotonic structure is present in the current calculation. The energy window $\sqrt{s_{NN}}\approx14$--$19$~GeV is where $T_{\rm f.o.}$
is closest to the pseudo-critical temperature $T_c(R=2\text{ fm})\approx160$~MeV
(Table~\ref{tab:fo}); note that the volume spread in $C_{BS}$ is nearly constant across the BES range, with
$7.7$~GeV (where all $T_{\rm f.o.}$ are still well below $T_c$), not at
$14$--$19$~GeV. A future calculation including the effects of the deconfinement
crossover on the susceptibilities is of particular interest in the $14$--$19$~GeV window.

The HRG prediction (black dashed) rises more steeply from $\approx0$ to
$\approx0.45$ across the BES range, because the HRG includes the full
hadronic spectrum of kaons and hyperons while the PNJL mean field suppresses
strangeness excitation through the large quasi-quark mass below $T_c$.
The lattice QCD band (Bazavov~et~al.~\cite{Bazavov3,Bazavov2014}, gray,
at $\mu_B=0$) spans $C_{BS}\approx0.22$--$0.34$ at $\sqrt{s_{NN}}=7.7$~GeV
and $\approx0.44$--$0.52$ at $200$~GeV.
At low energies ($\sqrt{s_{NN}}\lesssim11$~GeV), the PNJL results lie below
both the Boltzmann-HRG and the lattice band, reflecting the strong strangeness
suppression in the confined phase. At intermediate and high energies, however,
the PNJL values rise above the Boltzmann-HRG: in PNJL, each strange
quasi-quark simultaneously carries $B=1/3$ and $S=-1$, giving a stronger
direct B–S correlation than the Boltzmann-HRG, where baryons and strange
mesons contribute to $\chi_{BB}$ and $\chi_{BS}$ separately.
At $\sqrt{s_{NN}}=200$~GeV, the PNJL results ($C_{BS}\approx0.47$--$0.50$)
fall within or at the lower edge of the lattice QCD band ($0.44$--$0.52$),
indicating that the PNJL mean field captures a substantial fraction of the
continuum QCD baryon-strangeness correlation near $T_c$.

Panels~(b)--(d) show the fourth-order baryon-strangeness ratios. The ratio
$-c^{13}_{BS}/c^{(2)}_B$ [panel~(b)] is positive, rising steeply from near zero
at $2.4$~GeV to a maximum of $\approx0.108$--$0.118$ near $130$~GeV and then
decreasing slightly to $\approx0.100$--$0.107$ at $200$~GeV.
This quantity probes the third-order strangeness response at
fixed baryon chemical potential, and its positive sign indicates that the
strangeness-baryon correlation grows with the cube of the strangeness
chemical potential in the transition region. The ratio
$-c^{22}_{BS}/c^{(2)}_B$ [panel~(c)] is \emph{negative} throughout,
deepening from zero to $\approx-0.050$--$-0.054$ at $200$~GeV; it reflects
the quadratic curvature of the baryon-strangeness cross-susceptibility in
both $\mu_B$ and $\mu_S$ simultaneously. The ratio $-c^{31}_{BS}/c^{(2)}_B$
[panel~(d)] is small and positive ($\approx0.011$--$0.012$), encoding the
cubic baryon response at fixed strangeness. All fourth-order ratios follow
the same qualitative energy dependence as the leading-order $C_{BS}$,
apart from the slight turnover in panel~(b) above $130$~GeV,
confirming the internal consistency of the calculation.

\subsection{QCD Phase Diagram}
\label{sec:phasediagram}

\begin{figure}[htb]
\centering
\includegraphics[width=0.6\columnwidth]{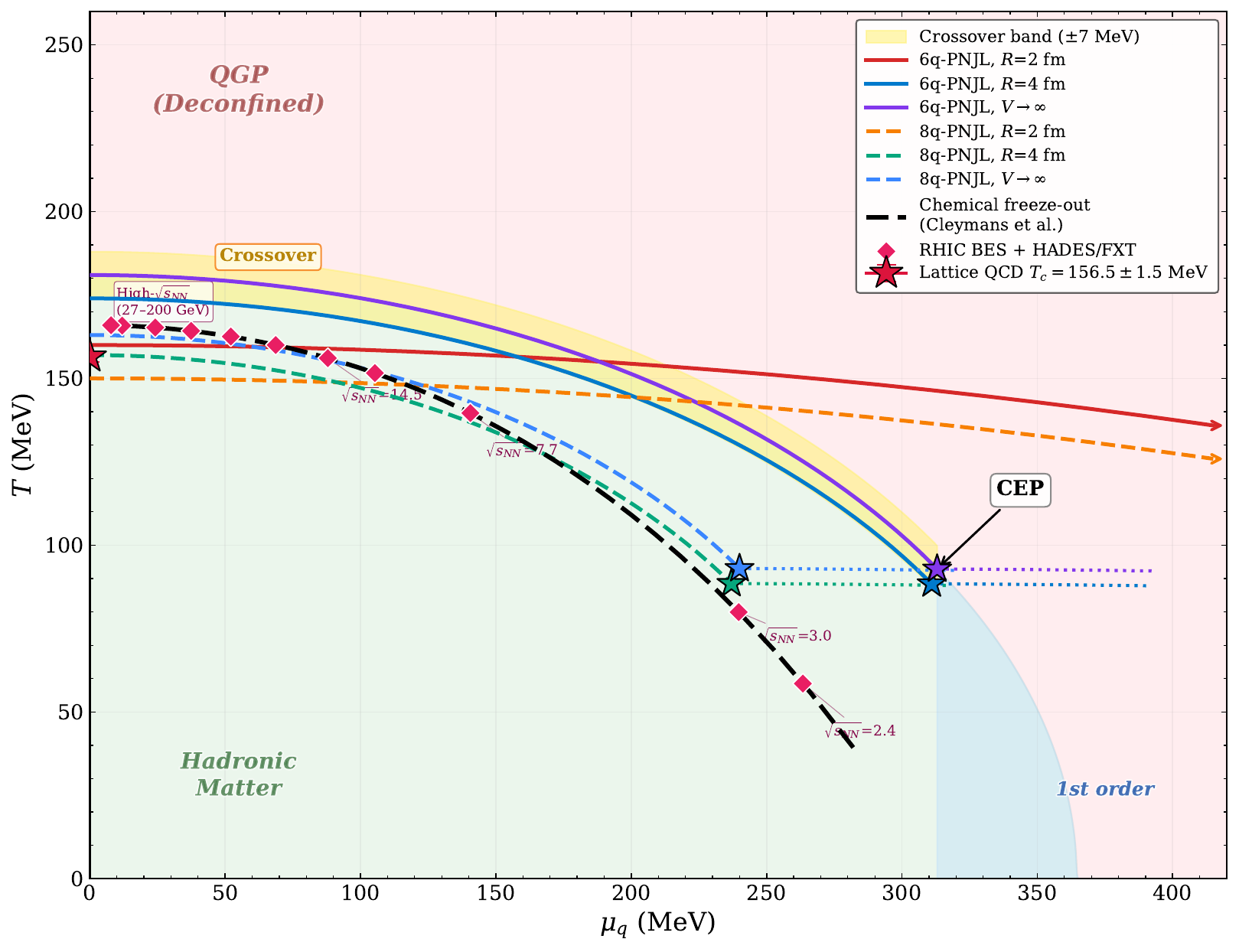}
\caption{(Color online) QCD phase diagram in the $(\mu_q=\mu_B/3,\,T)$
plane for all six PNJL configurations. Solid curves: 6q-PNJL ($R=2$~fm:
red; $R=4$~fm: blue; $V\to\infty$: purple); dashed curves: 8q-PNJL
($R=2$~fm: orange; $R=4$~fm: green; $V\to\infty$: cyan).
Stars ($\bigstar$): CEP locations (Table~\ref{table4}; filled: reliable 6q results;
open: 8q values included for completeness only --likely unreliable, see text);
dotted extensions: first-order transition line beyond the CEP. Yellow band: crossover width
($\pm7$~MeV). Black dash-dot curve: chemical freeze-out parametrization of
Cleymans~et~al.~\cite{cleymans}, with RHIC BES and HADES/STAR-FXT
freeze-out points (magenta diamonds) labeled by selected $\sqrt{s_{NN}}$
(GeV). Crimson star at $\mu_q=0$: lattice QCD crossover temperature
$T_c=156.5\pm1.5$~MeV~\cite{Bazavov_PLB2019}.}
\label{tc-mub}
\end{figure}

Figure~\ref{tc-mub} shows the QCD phase diagram in the
$(\mu_q=\mu_B/3,\,T)$ plane for all six PNJL configurations, together
with the chemical freeze-out curve and BES energy points.

For the six-quark parameter set, the configurations with $R=4$~fm and
$V\to\infty$ exhibit a first-order chiral phase transition terminating at
a CEP (Table~\ref{table4}), consistent with earlier finite-volume PNJL
studies~\cite{deb1,abhijit}. The $R=2$~fm system supports only a smooth
crossover throughout the accessible range because the finite-volume infrared
cutoff suppresses the long-wavelength fluctuations necessary to sustain a
first-order transition at this volume. The CEP shifts slightly toward lower
$\mu_q^c$ as $R$ decreases from $\infty$ to $4$~fm.

For the eight-quark parameter set, $T_c\approx162.5$~MeV (infinite volume)
per Ref.~\cite{saha}, and the CEP shifts to lower $\mu_q^c\approx240$~MeV
(Table~\ref{table4}). The 8q configurations remain deeply confined
at all BES freeze-out points; see the discussion of their limitations in Sec.~\ref{sec:results}.

\begin{table}[htb]
\centering
\caption{Critical end point (CEP) coordinates for PNJL configurations with
a first-order transition. $\mu_q^c=\mu_B^c/3$ is the quark chemical
potential at the CEP. The 6q-PNJL values are taken from Table~III of
Ref.~\cite{deb1}, which computed CEPs by comparing $\Omega$ at degenerate
minima using their own $V_{\rm cond}$ convention.
The 8q-PNJL values are marked as unreliable (see text);
they are listed for completeness but should not be interpreted as physical predictions.}
\begin{tabular}{lcc}
\toprule
Configuration & $\mu_q^c$ (MeV) & $T^c$ (MeV) \\
\midrule
6q-PNJL, $V\to\infty$ & 313 & 92.9 \\
6q-PNJL, $R=4$~fm     & 311 & 88.4 \\
8q-PNJL, $V\to\infty$ & 240$^*$ & 93.0$^*$ \\
8q-PNJL, $R=4$~fm     & 237$^*$ & 88.5$^*$ \\
\bottomrule
\multicolumn{3}{l}{$^*$ Likely unreliable: CEP $T^c$ coincides with 6q values to 0.1~MeV}\\
\multicolumn{3}{l}{\phantom{$^*$} despite different Polyakov potentials (see Sec.~\ref{sec:phasediagram}).}
\end{tabular}
\label{table4}
\end{table}

The chemical freeze-out curve passes through the crossover region at high
energies and descends to $\mu_q\approx263$~MeV at $\sqrt{s_{NN}}=2.4$~GeV,
approaching the first-order transition region for configurations with a CEP.
The 6q-PNJL CEP locations are shown in Fig.~\ref{tc-mub} and listed in
Table~\ref{table4}. The 8q-PNJL CEP locations are shown for completeness
but are unreliable: the 8q CEP temperatures ($T^c\approx93.0$ and $88.5$~MeV)
coincide to within $0.1$~MeV with the 6q values ($92.9$ and $88.4$~MeV)
despite using different Polyakov potentials, which is likely a numerical artifact.
The 8q CEP locations should not be interpreted as physical predictions.

The energy window $\sqrt{s_{NN}}\approx14$--$19$~GeV is where
$T_{\rm f.o.}$ is closest to $T_c\approx160$~MeV of the $R=2$~fm configuration
(visible in Fig.~\ref{tc-mub}). The volume spread in $C_{BS}$ ($\Delta C_{BS}\approx0.025$--$0.026$)
is nearly constant across the BES range. The 6q CEP at $\mu_q^c\approx313$~MeV is
far from the freeze-out trajectory at those energies ($\mu_q\approx88$~MeV),
confirming that any features in this energy window arise from pseudo-critical
temperature proximity, not CEP proximity.

The lattice crossover temperature $T_c^{\rm latt}=156.5\pm1.5$~MeV
(crimson star at $\mu_q=0$) lies below all PNJL predictions, a known
overestimate of the pseudo-critical temperature in mean-field PNJL
models~\cite{deb1,saha}. The PNJL overestimate of $T_c$ means that the
freeze-out curve reaches the pseudo-critical region at a higher collision
energy than expected from lattice QCD; with the lattice $T_c$ the
pseudo-critical crossing would occur closer to $\sqrt{s_{NN}}\approx11$~GeV.

\section{Summary and Conclusions}
\label{sec:summary}

We have computed leading-order and fourth-order cross-correlations among
the conserved charges baryon number ($B$), electric charge ($Q$), and
strangeness ($S$) in the three-flavor SU(3) PNJL model across the RHIC
Beam Energy Scan and beyond. The calculations span
$\sqrt{s_{NN}}=2.4$--$200$~GeV (HADES/GSI to top RHIC energy) with
physical freeze-out conditions, strangeness neutrality ($n_S=0$), and
isospin constraint ($n_Q/n_B=0.4$) all imposed self-consistently. Six
model configurations --two interaction orders (6q and 8q) crossed with three
system volumes ($R=2$~fm, $R=4$~fm, $V\to\infty$) --are studied. The three
six-quark configurations yield reliable susceptibility ratios across the BES
range; the eight-quark parameter set fails multiple consistency checks at
finite $\mu_B$ and is shown only in the phase diagram. The results are confronted with
HRG predictions evaluated under identical thermodynamic constraints and
with available lattice QCD data. The main findings are as follows.

\textbf{(i) Charge-strangeness correlations (Fig.~\ref{QS_Correlation}).}
$C_{QS}=-\chi_{QS}/\chi_{QQ}$ is negative throughout the BES range, with
$|C_{QS}|$ deepening monotonically from $C_{QS}\approx0$ at $2.4$~GeV to
$C_{QS}\approx-0.21$ at $200$~GeV for the six-quark infinite-volume
configuration. This deepening reflects the progressive thermal excitation of
strange quasi-quarks as $T_{\rm f.o.}$ rises toward $T_c$, and the sign is
set by the $QS$ quantum number product of strange quarks and kaons alike.
The PNJL mean-field still suppresses strangeness excitation relative to the full
hadronic and QCD spectra: the HRG reaches $C_{QS}\approx-0.24$ and the
lattice QCD band (Bazavov~et~al.) and the HRG-based estimate
(Karsch~\&~Redlich) together span $C_{QS}\approx-0.28$ to $-0.39$ at
$200$~GeV, more negative than the PNJL predictions. This systematic gap
is a direct measure of the missing hadronic resonance and strangeness
contributions below $T_c$ in the mean-field approximation. The three 6q configurations overlap closely,
confirming that $C_{QS}$ is much less sensitive to the infrared volume cutoff than $C_{BS}$: the
charge-strangeness response is less sensitive to the volume than the
baryon susceptibility $\chi_{BB}$ that appears in the denominator of $C_{BS}$.
The fourth-order QS ratios are all negative and smooth, deepening consistently with the leading order.

\textbf{(ii) Baryon-charge correlations (Fig.~\ref{BQ_Correlation}).}
$C_{BQ}=\chi_{BQ}/\chi_{BB}$ is positive throughout. The six-quark results
give $C_{BQ}\approx0.39$--$0.41$ at $\sqrt{s_{NN}}=2.4$~GeV, all within
$2$--$3\%$ of the model-independent low-energy limit $C_{BQ}\to n_Q/n_B=0.4$,
confirming that the baryon-dominated low-energy regime is correctly reproduced.
For $R=2$~fm at $2.4$~GeV the quasi-quarks are in the Fermi-sea regime
($M_u\approx61$~MeV, $\mu_q=263$~MeV), and the IR cutoff removes the
low-momentum modes; the near-$0.4$ agreement reflects this removal.
With increasing $\sqrt{s_{NN}}$, $C_{BQ}$ decreases smoothly
toward $\approx0.25$--$0.26$ at $200$~GeV as the flavor composition of the
thermally active medium shifts from a baryon-dominated state (where
$C_{BQ}\to Z/A\approx0.4$ for Au nuclei) toward a quasi-quark gas with
significant strangeness content. The HRG prediction
decreases from $\approx0.42$ to $\approx0.28$ across the BES range,
remaining above the PNJL results at all energies: in the PNJL mean field,
$\chi_{BB}$ is smaller than in the HRG (fewer quark modes contribute at low $\Phi$),
which suppresses both $C_{BQ}$ and $C_{BS}$ at high energy.
The fourth-order BQ ratios are all positive and decrease monotonically
from high values at low energy toward $\approx0.13$--$0.14$ at $200$~GeV.

\textbf{(iii) Baryon-strangeness correlations (Fig.~\ref{BS_Correlation}).}
$C_{BS}=-\chi_{BS}/\chi_{BB}$ rises monotonically from near zero at
$2.4$~GeV to $C_{BS}\approx0.47$--$0.50$ at $200$~GeV for the 6q
configurations, reaching about half the QGP limit ($C_{BS}\to1$).
This rise traces the growing thermal excitation of strange
quasi-quarks as $T_{\rm f.o.}$ approaches $T_c$: in the deeply confined
phase at low energies, $s$ quarks are thermally inaccessible and
$C_{BS}\approx0$; near $T_c$ the strangeness-carrying quasi-quarks are
progressively activated, driving $C_{BS}$ toward the quark-matter limit
of unity. All six-quark $C_{BS}$ curves show the same monotonic behaviour;
all Polyakov loop values remain small ($\Phi\leq0.08$), confirming the
system stays confined throughout the BES range. The energy window
$\sqrt{s_{NN}}\approx14$--$19$~GeV is where $T_{\rm f.o.}$ is closest to
$T_c(R=2\text{ fm})\approx160$~MeV. The volume spread ($\Delta C_{BS}\approx0.025$--$0.026$)
is nearly constant across the BES range, with $R=2$~fm giving the largest
$C_{BS}$ throughout. The HRG rises
more steeply to $\approx0.45$ at $200$~GeV; the lattice QCD band (Bazavov~et~al.) spans $\approx0.44$--$0.52$ at
$\sqrt{s_{NN}}=200$~GeV. At low energies the PNJL lies below the
Boltzmann-HRG; at intermediate and high energies it rises above the
Boltzmann-HRG (see text) and falls within the lattice band at $200$~GeV.
The fourth-order results should be treated as \emph{model predictions from
a mean-field calculation} rather than precision QCD benchmarks.

\textbf{(iv) Finite-volume effects.} The infrared cutoff $\lambda=\pi\hbar
c/R$ shifts $T_c$ downward with decreasing $R$ (from $181$~MeV at
$V\to\infty$ to $160$~MeV at $R=2$~fm for 6q), producing a systematic,
volume-dependent ordering in $C_{BS}$: the $R=2$~fm configuration gives
the \emph{largest} $C_{BS}$ throughout the BES range, because its IR cutoff
reduces $\chi_{BB}$ more than $\chi_{BS}$, raising their ratio. The ratios
$C_{QS}$ and $C_{BQ}$ show much smaller volume sensitivity, confirming
that the strangeness and charge susceptibilities are less affected by the
baryon-sector IR cutoff than the baryon diagonal susceptibility $\chi_{BB}$.
An $R=2$~fm system is relevant for peripheral heavy-ion or small-system
(p+A) collisions; the volume dependence of $C_{BS}$ ($\Delta C_{BS}\approx0.025$--$0.026$,
nearly constant across the BES range) may be observable if off-diagonal cumulants can be measured
as a function of centrality~\cite{amal1,abhijit}.

\textbf{(v) Eight-quark parameter set and its limitations.} The 8q-PNJL
reparametrization of Ref.~\cite{saha}, designed to reproduce the continuum
lattice QCD equation of state at $\mu_B=0$, yields vacuum constituent masses
($M_u^{\rm vac}\approx859$~MeV) much larger than the 6q values
($\approx264$~MeV). The 8q results are shown only in the phase diagram
(Fig.~\ref{tc-mub}), because three independent indicators show that the
8q parameter set is unreliable at finite $\mu_B$:
(1)~\emph{Deep confinement:} $c_2^B$ falls below the reliability threshold
($<5\times10^{-4}$) for the 8q, $R=4$~fm and $V\to\infty$ configurations at
all BES energies, and even the 8q, $R=2$~fm configuration has
$M_u\approx538$~MeV (about $63\%$ of its vacuum value $M_u^{\rm vac}\approx859$~MeV)
and $\Phi\leq0.007$ at all freeze-out temperatures. This constituent mass is
nearly unchanged even at $T_{\rm f.o.}$ above the quoted 8q chiral $T_c\approx150$~MeV,
indicating that the quoted $T_c$ is not consistent with the freeze-out behavior
and the system stays in extreme confinement throughout the BES range.
(2)~\emph{Consistency check failure:} The 8q, $R=2$~fm result gives
$C_{BQ}\approx0.35$ at $\sqrt{s_{NN}}=7.7$~GeV, inconsistent with the
model-independent Boltzmann limit of $n_Q/n_B=0.4$.
(3)~\emph{CEP temperature coincidence:} The 8q CEP temperatures
($T^c\approx93.0$ and $88.5$~MeV) coincide with the 6q values to within
$0.1$~MeV despite using different Polyakov loop potentials (exponential
vs.\ polynomial), which is likely a numerical artifact requiring further investigation.
Together, these failures indicate that the 8q reparametrization at finite $\mu_B$
is not physically reliable for susceptibility calculations along the freeze-out curve.
The 8q CEP locations (Table~\ref{table4}) are shown in the phase diagram for completeness but are marked as unreliable and should not be interpreted as physical predictions of the CEP's location.

\textbf{(vi) Numerical quality and experimental connection.}
All susceptibilities reported are quasiparticle (fixed mean-field) susceptibilities:
$\chi_{XY}=\partial^2 P_{\rm th}/\partial\mu_X\partial\mu_Y$ at fixed condensate,
which omits the mean-field response $\partial\sigma_f/\partial\mu_X$~\cite{Sasaki2007}.
The mean-field correction is positive-semidefinite for the diagonal susceptibilities
($\chi^{\rm fixed}_{XX}\leq\chi^{\rm full}_{XX}$), while the off-diagonal
susceptibilities and their ratios $C_{XY}$ have no definite ordering with respect
to the full result.
With the thermodynamically consistent pressure, $C_{BQ}$ lies within $2$--$3\%$
of $n_Q/n_B=0.4$ for all three 6q configurations at $\sqrt{s_{NN}}=2.4$~GeV,
confirming that the baryon-dominated low-energy limit is correctly reproduced.
The $R=2$~fm result ($\approx2\%$ below $0.4$) reflects IR-cutoff removal of
low-momentum Fermi modes ($M_u=61$~MeV, $\mu_q=263$~MeV, $\lambda=310$~MeV
removes the entire Fermi sea); the $R=4$~fm and $V\to\infty$ results ($\approx1$--$3\%$ above)
reflect the same Fermi-sea regime without the cutoff.
The leading-order finite-difference derivatives converge to $<0.1\%$ between
$h=10$ and $2.5$~MeV. All fourth-order points are retained in the figures.
The BQ fourth-order coefficients are well above noise ($>700$) at all energies
and are reliable throughout. For the BS and QS correlators,
at $\sqrt{s_{NN}}=2.4$ and $3$~GeV neither the truncation error nor the
finite-difference noise is fully controlled; all fourth-order results at these
two energies should be treated as indicative. At $\sqrt{s_{NN}}\geq7.7$~GeV
the fourth-order BS and QS results are reliable (signal-to-noise $>3$ for all panels).
The STAR Collaboration's measurement of off-diagonal cumulants $C_{p,k}$
across the BES range~\cite{STAR_offdiag} provides the closest experimental
proxy for $C_{BS}$, but $C_{p,k}$ has the opposite energy trend (positive
at low $\sqrt{s_{NN}}$, negative at high $\sqrt{s_{NN}}$) due to associated
production ($NN\to N\Lambda K^+$) at low energies. Full acceptance and
species-composition corrections are needed before a quantitative comparison
can be made with our thermodynamic $C_{BS}$; this is planned for a future study.

In conclusion, the cross-correlations $C_{QS}$, $C_{BQ}$, and $C_{BS}$ computed here provide a coherent set of mean-field PNJL predictions along the QCD freeze-out curve. The principal findings are: (a) $C_{BS}$ rises monotonically from zero toward $\approx0.47$--$0.50$ as the freeze-out temperature approaches $T_c$; $C_{BQ}$ decreases from $\approx0.4$ at low energies toward $\approx0.25$--$0.26$ at $200$~GeV; $C_{QS}$ deepens monotonically from $\approx0$ to $\approx-0.21$; (b) $C_{BS}$ lies below both Boltzmann-HRG and lattice QCD at low energies ($\sqrt{s_{NN}}\lesssim11$~GeV); at higher energies PNJL rises above the Boltzmann-HRG and enters the lattice band at $200$~GeV, reflecting the direct B–S correlation carried by strange quasi-quarks in the PNJL picture; (c) the low-energy Boltzmann limit $C_{BQ}\to0.4$ is reproduced to within $2$--$3\%$ by all three 6q configurations at $2.4$~GeV, confirming that the baryon-dominated low-energy regime is correctly described; (d) finite-volume effects are present in $C_{BS}$ ($\Delta C_{BS}\approx0.025$--$0.026$, nearly constant across the BES range) and arise from IR-cutoff suppression of $\chi_{BB}$ at $R=2$~fm; $C_{QS}$ and $C_{BQ}$ show much smaller volume sensitivity; (e) the fourth-order ratios provide first PNJL predictions beyond leading order along the physical freeze-out curve, to be treated as model estimates rather than QCD benchmarks, since no lattice QCD data at finite $\mu_B$ exist for comparison. These results motivate experimental measurements of the off-diagonal cumulant matrix at BES-II~\cite{STAR_BESII}, FAIR-CBM~\cite{CBM}, and NICA-MPD~\cite{NICA}, and theoretical studies that go beyond the mean-field approximation to incorporate hadronic fluctuations
and finite-density lattice constraints.

\acknowledgements
P.D.\ would like to thank the Women Scientist Scheme A (WOS-A) of the Department of Science and Technology (DST) for funding under grant no.\ SR/WOS-A/PM-10/2019 (GEN). Part of this work was presented at the Light Cone Conference 2017~\cite{DebFBS}.

\end{document}